\documentclass[10pt]{article}
\usepackage[letterpaper,margin=0.74in]{geometry}
\usepackage[T1]{fontenc}
\usepackage[utf8]{inputenc}
\usepackage{lmodern}
\usepackage{microtype}
\usepackage{graphicx}
\usepackage{booktabs}
\usepackage{longtable}
\usepackage{tabularx}
\usepackage{array}
\usepackage{calc}
\usepackage{enumitem}
\usepackage{caption}
\usepackage{float}
\usepackage{placeins}
\usepackage{xcolor}
\usepackage[hidelinks]{hyperref}
\usepackage{url}
\usepackage{amsmath,amssymb}

\setlist{nosep,leftmargin=1.4em}
\hypersetup{pdftitle={AeroMaps: Selective Transfer of Consumer-Map Interaction to Pilot-Facing Electronic Flight Bags},pdfauthor={Yukta Chikate}}
\title{\textbf{AeroMaps: Selective Transfer of Consumer-Map Interaction to Pilot-Facing Electronic Flight Bags}\\[0.5em]\large Design, implementation evidence, and a controlled evaluation framework}
\author{Yukta Chikate\\Independent Researcher\\\small ORCID: \href{https://orcid.org/0009-0005-7316-430X}{0009-0005-7316-430X}\\\small Contact: \href{mailto:yuktachikate14@gmail.com}{yuktachikate14@gmail.com}}
\date{October 2026}
\begin{document}
\maketitle
\begin{abstract}
Electronic Flight Bags (EFBs) already provide map-centric navigation, weather, traffic, and flight-planning functions, so map-centricity alone is not a research contribution. AeroMaps studies a narrower question: which consumer-map interaction patterns can be selectively transferred to pilot-facing software without obscuring aviation-specific state, provenance, or operational boundaries? The iOS prototype, implemented in SwiftUI and MapKit, integrates airport search, direct waypoint construction, weight-and-balance planning, fuel/reserve summaries, weather-briefing structures, ADS-B traffic integration, GPS route progress, deterministic risk-oriented planning, and an inspectable decision trace. The paper contributes an explicit selective-transfer rule, a native provenance view for planning stages, and an evidence-boundary model that separates implemented, simulated, and proposed components. A ten-task structural audit characterizes functional locality, while a counterbalanced pilot-study protocol defines task time, errors, backtracking, NASA-TLX, SUS, situation-awareness probes, and trace comprehension as outcome measures. Unlike a claim that a familiar map automatically improves safety, the proposed evaluation treats speed, correctness, awareness, and inspectability as joint criteria. 
\end{abstract}


\section{Introduction}\label{introduction}

Existing EFBs differ materially in usability even when they support similar flight-planning functions \cite{ref6}, yet published work does not establish a rule for deciding which familiar consumer-map interactions transfer appropriately to aviation. Current FAA guidance emphasizes accessibility, usability, and reliability rather than prescribing a particular mobile information architecture \cite{ref1,ref2}. The research gap is therefore not the absence of digital maps; it is the absence of a tested transfer rule that separates useful familiarity from aviation-specific semantics.

Pilots, like other mobile users, already encounter search-first place lookup, direct pan/zoom, recentering, route overlays, map layers, and progressive disclosure in consumer mapping systems. AeroMaps treats those patterns as candidate interaction primitives rather than as evidence of safety. The motivating question is whether selected map interactions can reduce application-navigation demand while keeping aviation-specific state explicit and recoverable.

The distinction matters because transfer is not automatically
beneficial. Interface consistency can support transfer when mappings
remain structurally similar \cite{ref8}, but familiar surface cues can also
produce inappropriate transfer when the underlying task semantics differ
\cite{ref9}. Aviation therefore cannot simply copy a consumer map. The
design must preserve domain-specific data semantics, recoverability,
visibility of system state, and operational boundaries while selectively
reusing interactions that are already familiar.

The second design problem is transparency. As planning support becomes
more automated, a recommendation that is easy to trigger should not
become harder to inspect. AeroMaps therefore records the current Flight
Feasibility and Metrics (FFM) planning path as a structured tree
containing typed steps, parent links, inputs, outputs, latency, status,
and narration. In the current build the planning path is deterministic, with optional mock or backend responses used for development. The trace mechanism records the planning stages and their provenance so the interface can expose how a recommendation was produced.

This paper makes four contributions:

\begin{itemize}
\item
  An explicit \emph{selective-transfer rule}: reuse familiar consumer-map interaction grammar only where its meaning remains valid in aviation, while preserving aviation-specific state and semantics.
\item
  An implemented iOS architecture with a native, inspectable provenance view that records planning stages as typed trace nodes with inputs, outputs, latency, status, and narration.
\item
  An evidence-boundary model that distinguishes implemented, live-data, simulated, deterministic, and proposed components so interface claims remain separate from data-fidelity or safety claims.
\item
  A 10-task structural audit plus a controlled evaluation protocol for testing task time, errors, backtracking, workload, situation awareness, and trace comprehension against a feature-equivalent hierarchical baseline.
\end{itemize}

Section~2 reviews EFB human factors, transfer, and current map-centric products; Section~4 describes the AeroMaps implementation and trace architecture; Sections~5--7 present the structural audit, evidence boundary, and controlled pilot protocol; Section~8 discusses implications and specifies the planned runtime benchmark for RQ5; Sections~9--11 cover limitations, reproducibility, and conclusions.

\section{Background and Related
Work}\label{background-and-related-work}

\subsection{Electronic Flight Bags as human-machine
systems}\label{electronic-flight-bags-as-human-machine-systems}

FAA AC 91-78A describes acceptable use of EFB functionality for Part 91
operators, while AC 120-76E provides operational authorization guidance
for Parts 91K, 121, 125, and 135 \cite{ref1}, \cite{ref2}. AC 120-76E explicitly
links replacement of paper information to equivalent accessibility,
usability, and reliability. These documents do not prescribe a
particular mobile information architecture, but they make clear that
operational acceptability depends on more than the presence of features.

Operational and empirical work shows why app-specific evaluation is
necessary. A Volpe/FAA study of airline EFB information management
identified recurring concerns around setup, training, reliability,
electronic documents, distraction, workload, head-down time, and
difficulty finding needed information \cite{ref5}. A study of three
commercial flight-planning applications with 30 ab-initio pilots found
meaningful differences across task success, completion time, efficiency,
learnability, NASA-TLX, and SUS, demonstrating that ``EFB'' is not a
single usability condition \cite{ref6}. Analyses of EFB safety reports have
similarly identified training, distraction/workload, and inhibited
access to information as important human-factors issues \cite{ref7}.

The broader evidence is mixed rather than uniformly favorable. Suppiah
et al. found strong effects of expected versus unexpected approach
conditions on workload but did not find a significant EFB-versus-paper
workload difference in their study \cite{ref14}. More recent simulator work
continues to show that workload depends on the automation mode and
operating context in which an EFB is used \cite{ref15}. These findings
support the position taken here: the relevant question is not whether
EFBs are generally good or bad, but whether a specific interaction
architecture supports a specific set of pilot tasks under realistic
constraints.

\subsection{Situation awareness, workload, and interface
organization}\label{situation-awareness-workload-and-interface-organization}

Endsley defines situation awareness in terms of perception of relevant
elements, comprehension of their meaning, and projection of their status
into the near future \cite{ref3}. In dynamic tasks, attention and working
memory are limited resources; Wickens' multiple-resource account
explains why concurrent information-processing demands can interfere
when they compete for overlapping resources \cite{ref4}. An interface can
therefore create workload not only through the amount of information
shown but also through the effort required to locate, interpret, and
return to information.

The AeroMaps design does not assume that fewer screens necessarily imply
lower workload. A map-first layout could become visually overloaded, and
persistent spatial context could still be harmful if important state is
ambiguous. The hypothesis is narrower: when frequently used actions
remain visible or directly retrievable around a stable map context,
unnecessary application-navigation demand may be reduced. That
hypothesis must be evaluated alongside error rate and situation
awareness, not only speed or preference.

\subsection{Familiar interaction patterns and
transfer}\label{familiar-interaction-patterns-and-transfer}

Human-computer interaction research has long treated consistency as a
transfer problem. Tanaka, Eberts, and Salvendy modeled interface
consistency partly in terms of similarity between task methods and the
transfer that similarity enables \cite{ref8}. At the same time, Finstad
showed that familiar-looking interfaces can produce inappropriate
transfer when the apparent analogy does not match the task structure
\cite{ref9}. Together, these findings motivate a cautious design principle:
familiarity is useful only where the underlying mapping remains valid.

For AeroMaps, the transferable layer is therefore limited to interaction
grammar: search-first place lookup, direct map manipulation,
recentering, route visualization, layer controls, and progressive
disclosure. Aviation-specific symbology, authoritative data, performance
calculation, airspace interpretation, weather semantics, and operational
responsibility remain domain-specific. Google Maps is a motivating
example of the learned consumer-map grammar, not a design standard,
benchmark, or affiliated product.

\subsection{Existing map-centric EFBs}\label{existing-map-centric-efbs}

Commercial EFBs already provide map-centered workflows, so AeroMaps does not claim novelty from putting a map at the center of the interface. ForeFlight documents a Maps view with weather, traffic, and configurable layers, while its Weight \& Balance function is available as a dedicated view and, for some plans, from Flights \cite{ref20,ref21}. Garmin Pilot provides a dynamic moving map, aviation weather overlays, flight planning, and graphical weight and balance; its newer Flights page is described as the central hub for planning and briefing \cite{ref22,ref23}. FltPlan Go likewise exposes Maps and Weather functions, while public documentation places Weight \& Balance on the dashboard/tools path \cite{ref24,ref25}.

The distinction studied here is therefore architectural rather than categorical: AeroMaps makes an explicit selective-transfer rule part of the design method, keeps a provenance trace native to the planning workflow, and publishes a fidelity boundary that labels which prototype components are live, simulated, deterministic, or proposed. Table~\ref{tab:products} summarizes the comparison at the level supported by public product documentation; it is not a hands-on performance benchmark.

\begin{table}[t]
\centering
\caption{Public-document comparison of map-centric EFB organization. ``Not documented'' means the cited public product material does not describe the feature; it is not proof that no internal mechanism exists.}
\label{tab:products}
\scriptsize
\setlength{\tabcolsep}{3.2pt}
\begin{tabularx}{\linewidth}{@{}p{0.13\linewidth}p{0.16\linewidth}p{0.19\linewidth}p{0.17\linewidth}p{0.16\linewidth}X@{}}
\toprule
\textbf{App} & \textbf{Map-centric surface} & \textbf{W\&B location} & \textbf{Weather location} & \textbf{Inspectable decision trace} & \textbf{Fidelity labels} \\\\
\midrule
AeroMaps & Map is primary planning context & Bottom-sheet / planner sheet & Map-adjacent weather panel & Native typed planning trace & Explicit live / simulated / deterministic / proposed boundary \\\\
ForeFlight & Maps view with layers & Dedicated W\&B; integrated with Flights on eligible plans & Map layers and briefing tools & Not documented in cited public material & Not a prototype-fidelity taxonomy in cited public material \\\\
Garmin Pilot & Dynamic moving map; Flights hub for planning & Graphical W\&B within planning workflow & Map overlays and briefing functions & Not documented in cited public material & Not a prototype-fidelity taxonomy in cited public material \\\\
FltPlan Go & Maps section & Dashboard / Tools W\&B path & Maps/Weather sections & Not documented in cited public material & Not a prototype-fidelity taxonomy in cited public material \\\\
\bottomrule
\end{tabularx}
\end{table}

The later comparative study should quantify interaction cost rather than infer it from this table. The Keystroke-Level Model (KLM) provides a standard expert-task prediction framework \cite{ref17}; touchscreen adaptations such as the Touch-Level Model and mobile KLM extensions provide more appropriate operators for taps and gestures \cite{ref18,ref19}. Requirement R2 also follows the recognition-rather-than-recall principle: frequently needed actions should be visible or readily retrievable rather than requiring users to remember application structure \cite{ref26}.

\begin{figure}[t]
\centering
\includegraphics[width=0.98\linewidth]{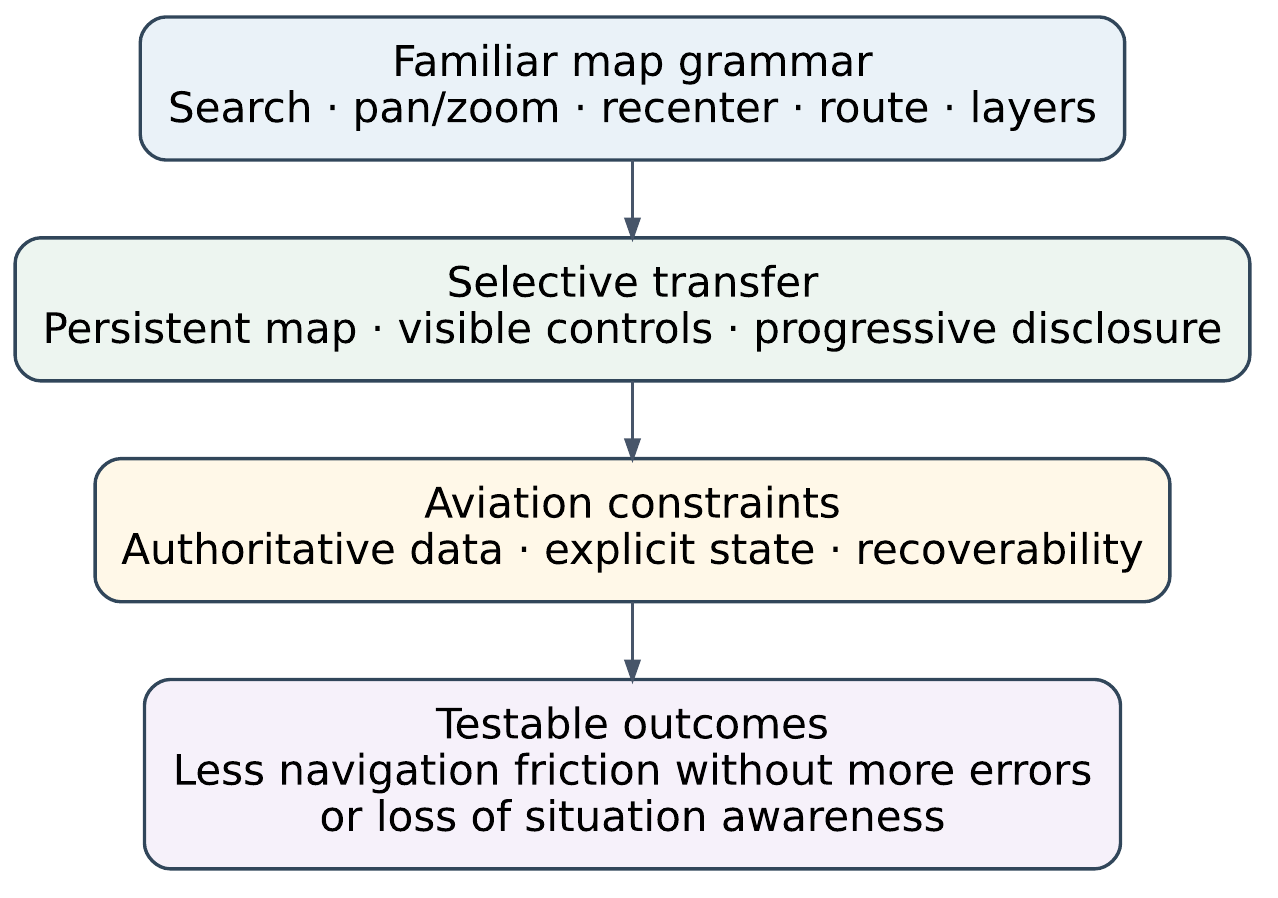}
\caption{Research logic for the familiarity-transfer hypothesis. Familiar map interactions are selectively reused only after aviation-specific constraints are made explicit. Human-performance benefits remain hypotheses until tested with pilots.}
\label{fig:1}
\end{figure}

\section{Research Questions and Design Requirements}\label{research-questions-and-design-requirements}

The research questions separate implementation questions that can be
answered from the current artifact from human-performance questions that
require a controlled study.

\begin{itemize}
\item
  RQ1 - Functional locality: How much of the representative
  planning/navigation workflow can remain anchored to a persistent map
  rather than requiring top-level context changes?
\item
  RQ2 - Interaction performance: Relative to a feature-equivalent
  hierarchical baseline, does the map-first architecture reduce
  completion time and navigational backtracking without increasing task
  errors?
\item
  RQ3 - Cognitive effects: Does the architecture reduce subjective
  workload while remaining non-inferior on situation-awareness measures?
\item
  RQ4 - Inspectability: Can a planning recommendation remain reviewable through a structured trace without placing the observability backend in the flight-facing critical path?
\item
  RQ5 - Runtime cost: Does retaining the map as a persistent view keep frame rate, memory use, and traffic-update latency within pre-specified targets as annotation load increases?
\end{itemize}

\begin{table}[t]
\centering
\caption{Design requirements derived from the research framing.}
\label{tab:reqs}
\footnotesize
\setlength{\tabcolsep}{4pt}
\begin{tabularx}{\linewidth}{@{}p{0.21\linewidth}p{0.39\linewidth}X@{}}
\toprule
\textbf{Requirement} & \textbf{AeroMaps design response} & \textbf{Evaluation implication} \\\\
\midrule
R1. Preserve spatial context & Keep MapKit mounted as the primary workspace; expose tools through overlays, sheets, and direct controls. & Measure context changes, backtracking, task time, and map-context loss. \\\\
R2. Prefer recognition over recall & Keep search, layer, route, location, and mode actions visible or directly retrievable. & Measure wrong selections, recovery, learning effects, and workload. \\\\
R3. Avoid false familiarity & Reuse map gestures only where task semantics remain valid; preserve aviation terminology and state. & Track errors and situation awareness; speed alone is insufficient. \\\\
R4. Use progressive disclosure & Move detailed W\&B, weather, airport, and planning information into sheets/modals without discarding map context. & Assess legibility and whether critical state becomes hidden. \\\\
R5. Preserve provenance & Record planning stages as typed trace nodes with inputs, outputs, latency, status, and narration. & Measure explanation accuracy, review time, and confidence calibration. \\\\
\bottomrule
\end{tabularx}
\end{table}

\section{System Design and
Implementation}\label{system-design-and-implementation}

\subsection{Pilot-facing interaction
architecture}\label{pilot-facing-interaction-architecture}

AeroMaps is an iOS application built with Swift and SwiftUI, using
MapKit for the map surface and CoreLocation for device position and
heading. The top-level application contains Map, Flights, and Library
contexts. The Map context carries the primary planning workflow: airport
search, direct waypoint placement, route state, map layers, floating
location/mode controls, a draggable bottom sheet, weight-and-balance and
performance planning, weather briefing surfaces, and FFM plan actions.\footnote{The current design specification expands FFM as ``Flight Feasibility and Metrics.'' An earlier project README used a different expansion; this paper uses the term that matches the current deterministic planner implementation.}
This layout mirrors the repeatable demonstration sequence in the current
artifact documentation, which begins with the map and repeatedly returns
to it as the spatial anchor.

The high-level operational flow is plan, fly, and review. During
planning, the user selects/searches locations, constructs a route, sets
aircraft and loading parameters, reviews reserve/performance
information, and can invoke risk-oriented planning. During flight, GPS
updates route progress, next-waypoint state, and cross-track deviation.
During review, the user can inspect the route and its planning trace,
then revise or save the plan. These are prototype interaction states;
they are not claims of operational approval.

\begin{figure}[!htbp]
\centering
\includegraphics[width=0.68\linewidth]{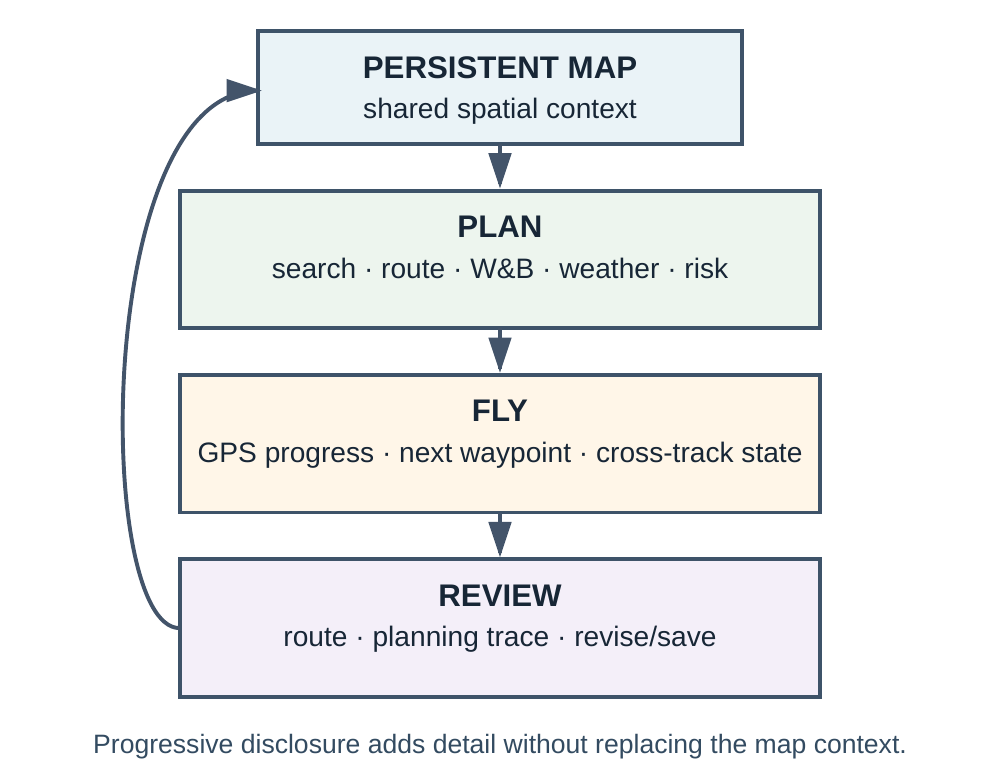}
\caption{Plan--fly--review interaction loop. The persistent map is the spatial anchor; detailed tools are disclosed as needed rather than replacing the primary context.}
\label{fig:2}
\end{figure}

\subsection{Software architecture}\label{software-architecture}

The current prototype uses a centralized observable state object,
MapState, to coordinate camera state, route and waypoints, selection,
layers, saved routes, navigation progress, and planning outputs.
LocationManager, WeatherService, and LiveFlightService are injected as
shared services. The MapKit bridge is kept mounted across tab changes as a deliberate runtime design choice. updateUIView guards expensive work behind state-change checks, while live traffic annotations are updated by identifier so moving aircraft do not require a complete overlay rebuild. The current preprint does not report Instruments measurements; Section~8 treats frame rate, memory, and annotation-update latency as required runtime evidence for RQ5.

Traffic is provided by LiveFlightService, which can query the OpenSky Network for aircraft state \cite{ref13} and uses a procedural fleet when no usable live response is available. WeatherService supplies simulated METAR/TAF-shaped values and briefing structures in the current build. FFM planning computes geometry, reserve/altitude policy checks, per-leg risk representation, and advisory output through deterministic logic, with mock/backend responses available for development. Table~\ref{tab:fidelity} records the fidelity of each data path so interface claims remain separable from data-source claims.

\begin{figure}[t]
\centering
\includegraphics[width=0.98\linewidth]{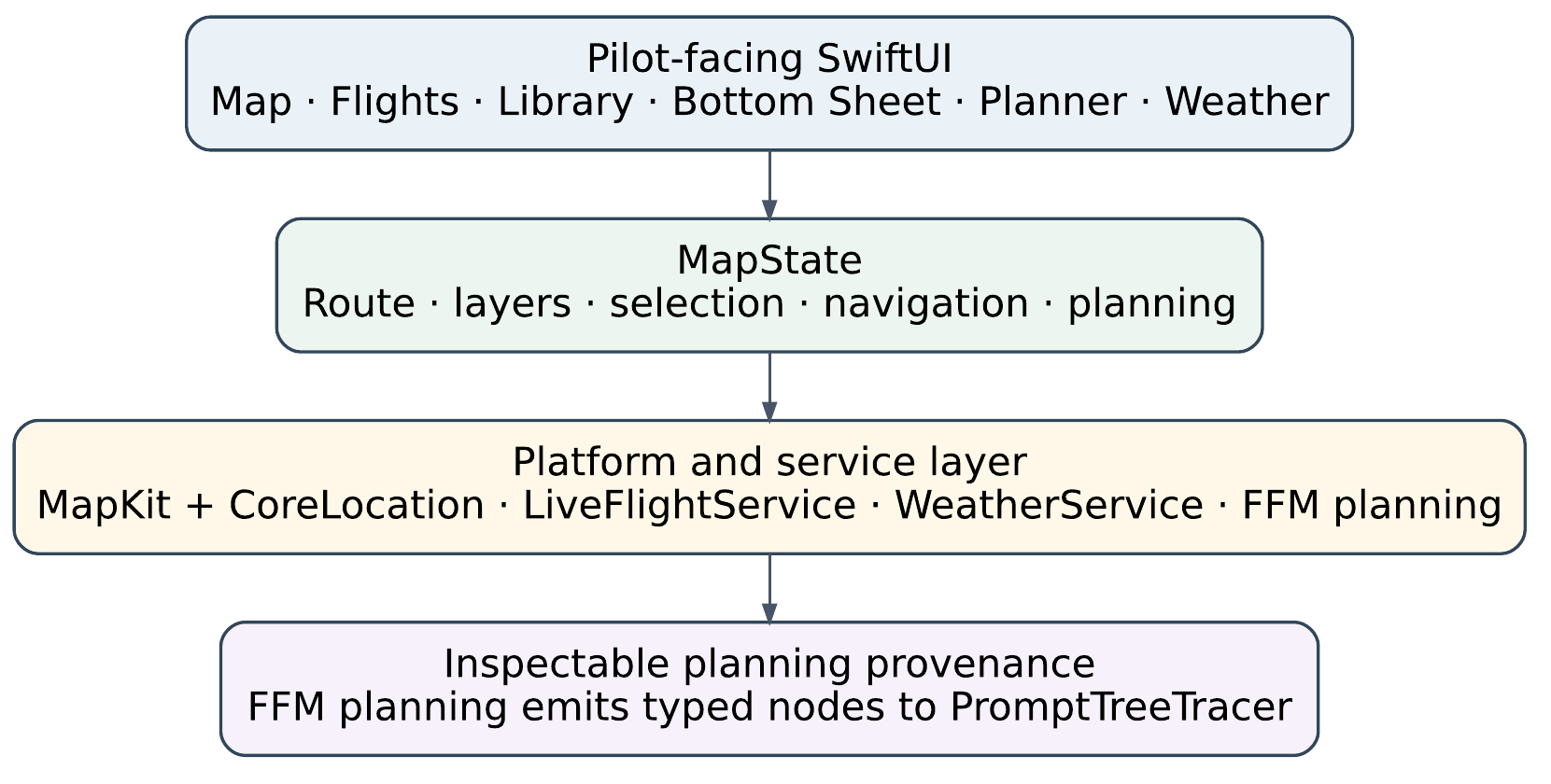}
\caption{AeroMaps software architecture. Pilot-facing SwiftUI views are coordinated through MapState and service-specific mapping, traffic, weather, planning, and trace components. Data fidelity is summarized separately in Table~\ref{tab:fidelity}.}
\label{fig:3}
\end{figure}

\begin{table}[t]
\centering
\caption{Technology stack and current implementation role.}
\label{tab:techstack}
\footnotesize
\setlength{\tabcolsep}{4pt}
\begin{tabularx}{\linewidth}{@{}p{0.22\linewidth}p{0.27\linewidth}X@{}}
\toprule
\textbf{Layer / component} & \textbf{Technology} & \textbf{Current role} \\
\midrule
Mobile UI & Swift, SwiftUI, iOS 17 & Map, Flights, Library, bottom sheet, planner, weather, and trace views. \\
Mapping and location & MapKit, CoreLocation & Persistent map, camera, direct manipulation, device position, and heading. \\
Application state & MapState (ObservableObject) & Central coordination of route, layers, selection, navigation, saved state, and planning. \\
Traffic & LiveFlightService + OpenSky Network & OpenSky ADS-B state when reachable; procedural fallback otherwise. \\
Weather & WeatherService & Simulated METAR/TAF-shaped and briefing data in the current build. \\
Planning & FFM - Flight Feasibility and Metrics & Deterministic geometry, policy, risk, and advisory path; development mocks/backends supported. \\
Traceability & PromptTreeTracer + SwiftUI visualizer & Records typed planning nodes and renders an inspectable trace inside the app. \\
External observability & FastAPI + SQLite + React Flow Explorer & Designed export/review path outside the flight-facing interaction. \\
\bottomrule
\end{tabularx}
\end{table}

\subsection{Inspectable decision
support}\label{inspectable-decision-support}

The current decision-trace mechanism models a planning run as a session
containing nodes linked by parent identifier. Each node stores a name,
type, human-readable inputs and outputs, latency, status, timestamp, and
narration. The current FFM planning path produces a root planning node
and child stages corresponding to geometry, policy checks, risk
representation, and advisory synthesis.\footnote{One legacy schema label uses the string ``llm'' for advisory synthesis. No live language model is in the current planning loop; the label is treated as a historical type name rather than evidence of model inference.}

A native SwiftUI visualizer recursively renders the trace and exposes
narration, inputs, and outputs. A separate Explorer design provides a
Python tracing SDK, FastAPI ingestion service, SQLite store, and React
Flow graph UI. The node models are similar enough for a proposed
bulk-export mapping, but the external bridge remains a designed
integration rather than a completed operational dependency. Keeping the
mobile trace authoritative prevents observability infrastructure from
being placed in the route-planning critical path.

\begin{figure}[!htbp]
\centering
\includegraphics[width=0.66\linewidth]{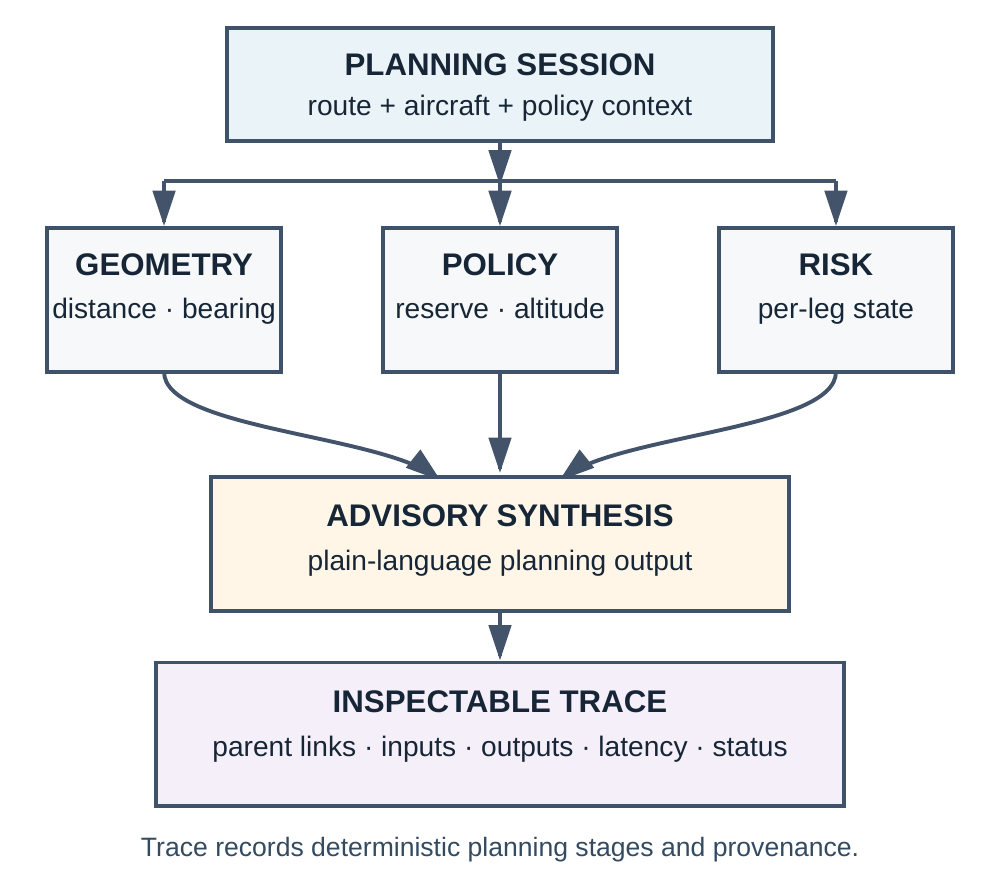}
\caption{Current FFM planning trace model. Geometry, policy, risk, and advisory stages are recorded as typed provenance nodes and exposed for inspection.}
\label{fig:4}
\end{figure}
\FloatBarrier

\section{Structural Interaction Audit}\label{artifact-based-prototype-audit}

\subsection{Method}\label{method}

Before a pilot study, the implemented prototype can be inspected for structural properties of its information architecture. The ten audit tasks were anchored to recurring EFB information-management and flight-planning activities described in the FAA/Volpe literature and public EFB documentation \cite{ref5,ref20,ref22,ref24}, then operationalized against functions implemented in AeroMaps. For each task we recorded the starting context, whether a top-level transition is required, and the principal interaction path. The audit remains descriptive rather than a performance comparison; it operationalizes functional locality and defines the tasks that a later KLM/TLM and commercial-app comparison should score.

\begin{table}[t]
\centering
\caption{Representative task-path audit operationalized from recurring EFB task categories in FAA/Volpe and public EFB documentation.}
\label{tab:taskaudit}
\footnotesize
\setlength{\tabcolsep}{4pt}
\begin{tabularx}{\linewidth}{@{}p{0.25\linewidth}p{0.13\linewidth}p{0.18\linewidth}X@{}}
\toprule
\textbf{Representative task} & \textbf{Starts on Map?} & \textbf{Top-level switch?} & \textbf{Principal interaction path} \\
\midrule
Search an airport & Yes & No & Search field $\rightarrow$ query $\rightarrow$ airport/detail sheet \\
Add route waypoints & Yes & No & Direct taps on map $\rightarrow$ waypoint chips/route update \\
Open weight \& balance & Yes & No & Bottom sheet $\rightarrow$ W\&B / Flight Planner \\
Open weather briefing & Yes & No & Bottom-sheet action $\rightarrow$ Weather Panel \\
Toggle map layers & Yes & No & Layer controls $\rightarrow$ overlay state \\
Clear or reset route & Yes & No & Clear Route $\rightarrow$ clean map state \\
Recenter to current location & Yes & No & Floating location control \\
Change map mode & Yes & No & Floating mode control \\
Inspect flights & No & Yes & Flights tab \\
Open document library & No & Yes & Library tab \\
\bottomrule
\end{tabularx}
\end{table}

\subsection{Audit result and
interpretation}\label{audit-result-and-interpretation}

Eight of the ten traced tasks are local to the Map context; traffic inspection and the document library occupy separate top-level contexts. This establishes the design property targeted by RQ1: the current implementation concentrates routine planning/navigation actions around a persistent map. Because the externally anchored task categories were operationalized against the AeroMaps implementation, the resulting 8-of-10 locality count is still a structural property of this design rather than independent evidence of human-performance benefit. Comparative efficiency is reserved for the feature-matched baseline study in Section~7.

The audit also reveals the principal design trade-off. Keeping more
actions near the map reduces application-level context switching, but it
increases pressure on the map surface, bottom sheet, and overlay
hierarchy. The controlled study must therefore test both sides of the
trade: navigation friction may decrease while visual density,
inadvertent activation, or mode ambiguity could increase. A favorable
result requires lower interaction cost without an error or awareness
penalty.

\section{Data Fidelity and Safety
Boundary}\label{data-fidelity-and-safety-boundary}

Evaluation of the interface requires a separate account of the fidelity of the data driving it. Table~\ref{tab:fidelity} therefore distinguishes implemented data paths, simulated sources, and planned integrations. This prevents interface behavior from being interpreted as evidence of data accuracy.

\begin{table}[t]
\centering
\caption{Evidence boundary for current AeroMaps components.}
\label{tab:fidelity}
\scriptsize
\setlength{\tabcolsep}{4pt}
\begin{tabularx}{\linewidth}{@{}p{0.19\linewidth}p{0.36\linewidth}X@{}}
\toprule
\textbf{Capability} & \textbf{Current fidelity} & \textbf{Supported claim} \\\\
\midrule
Device position / heading & CoreLocation position and heading when permission and hardware are available. & Navigation state can consume device position and heading updates. \\\\
ADS-B traffic & OpenSky positions when reachable; procedural fallback otherwise. & UI/service can display and update traffic; fallback aircraft are not real traffic. \\\\
Map and search & MapKit plus local/catalog/search mechanisms. & Map-first search and selection workflow is implemented. \\\\
Weather & Simulated values structured like METAR/TAF and briefing data. & Weather interaction can be evaluated; meteorological accuracy cannot be claimed. \\\\
FFM planning & Deterministic planning path with development mocks/backends. & Planning and trace behavior can be evaluated at software level. \\\\
Prompt tree & Trace of the current planning code path. & Provenance mechanism is implemented and inspectable. \\\\
External Explorer & Export/annotation design exists. & Interoperability remains an integration target. \\\\
\bottomrule
\end{tabularx}
\end{table}

The prototype is a research artifact, not an FAA-authorized navigation product.

\subsection{Degraded operation requirements}\label{degraded-operation}

Current behavior is strongest where the prototype already has an explicit fallback: if OpenSky yields no usable traffic, LiveFlightService can render a procedural fleet for development. That fallback must be visibly distinguishable from live traffic in any evaluation. The supplied design evidence does not establish production-grade behavior for network loss, stale aeronautical data, or GPS loss; those cases are therefore treated as requirements rather than as implemented safety claims. A deployment-oriented build should (i) surface loss or age of external data, (ii) prevent simulated/fallback traffic from being mistaken for live traffic, (iii) expose loss of position/heading state rather than silently continuing guidance, and (iv) retain only functions whose cached data remain valid.

\subsection{Readability and accessibility requirements}\label{readability-accessibility}

The current SwiftUI implementation provides platform accessibility primitives, but this preprint does not claim a completed accessibility certification. Before empirical use, interactive controls should be audited against Apple guidance for a 44-by-44 point default hit region \cite{ref27}, and text/layouts should be tested across Dynamic Type sizes \cite{ref28}. Dark presentation can support lower-light use, but sunlight readability requires separate device-level testing. These checks should be reported as measured interface properties rather than inferred from screenshots.

\section{Controlled Pilot Evaluation
Protocol}\label{controlled-pilot-evaluation-protocol}

The central familiarity-transfer hypothesis requires human-subject
evidence. A fair experiment should isolate interaction architecture from
feature availability. Comparing AeroMaps directly with a commercial EFB
would confound information design with data coverage, business logic,
database quality, feature set, and prior training. The recommended
baseline is therefore a feature-equivalent prototype that presents the
same tasks and data through a more hierarchical menu architecture.

\subsection{Participants and design}\label{participants-and-design}

The planned confirmatory sample is n=16 licensed pilots or student pilots who have completed sufficient navigation training to understand the tasks. In a paired, two-sided design this is an appropriate planning target for a large standardized within-subject effect (approximately $d_z=0.8$) at roughly 80\% power; the final protocol should recompute power from the pre-registered primary outcome and any pilot variance estimate. Prior EFB experience and total flight experience should be recorded because they may moderate transfer.

The experiment uses a counterbalanced within-subject crossover (AB/BA). The feature-equivalent baseline should be built from the same codebase using a compile-time or configuration flag such as \texttt{HIERARCHICAL\_BASELINE}: data, calculations, and visual content remain the same, while W\&B, weather, and layer functions move from map-adjacent sheets/controls into hierarchical tabs and menus. This isolates interaction architecture more cleanly than comparing different applications. For H4, the pre-registered non-inferiority margin should require situation-awareness probe accuracy under AeroMaps to be no worse than 10 percentage points below the baseline.

No human-subject data are included in this preprint. Any future
participant study should receive the appropriate institutional
ethics/IRB determination before recruitment, with informed consent,
privacy controls, and a clear statement that the prototype is for
research rather than operational navigation.

\begin{figure}[!htbp]
\centering
\includegraphics[height=0.38\textheight,keepaspectratio]{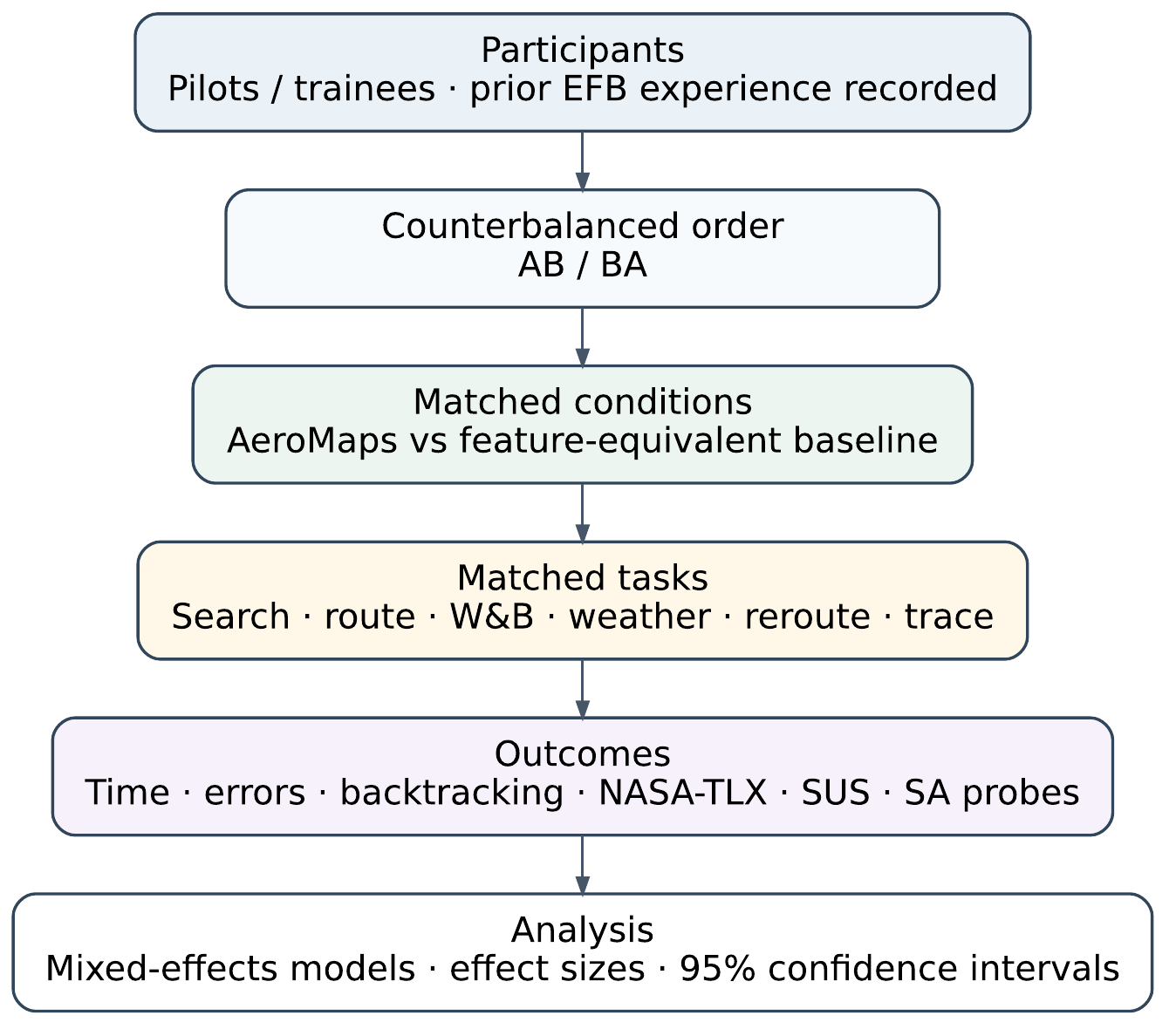}
\caption{Proposed controlled evaluation. A counterbalanced within-subject design compares AeroMaps with a feature-equivalent hierarchical baseline while holding task content and information constant.}
\label{fig:5}
\end{figure}
\FloatBarrier

\subsection{Tasks and outcome measures}\label{tasks-and-outcome-measures}

Table~\ref{tab:measures} lists the primary measures used to test interaction efficiency, correctness, workload, usability, situation awareness, and trace comprehension.

\begin{table}[H]
\centering
\caption{Proposed pilot-study measures.}
\label{tab:measures}
\scriptsize
\setlength{\tabcolsep}{4pt}
\begin{tabularx}{\linewidth}{@{}p{0.18\linewidth}p{0.38\linewidth}X@{}}
\toprule
\textbf{Domain} & \textbf{Primary measures} & \textbf{Rationale} \\\\
\midrule
Interaction efficiency & Task completion time; backtracks; context switches; recovery time after an injected change. & Tests whether architecture reduces navigation friction. \\\\
Task correctness & Completion; wrong selections; route/planning errors; missed constraints. & Prevents a faster interface from being judged better if error increases. \\\\
Workload & NASA-TLX subscales and overall workload \cite{ref10}. & Captures perceived mental, temporal, effort, performance, physical, and frustration dimensions. \\\\
Usability & System Usability Scale (SUS) \cite{ref11}; interpretation should use published SUS benchmarks \cite{ref29}. & Provides a standard global usability measure for each condition. \\\\
Situation awareness & SAGAT-inspired or structured route/weather/traffic/risk probes \cite{ref12}. & Tests whether context retention is purchased at the cost of awareness. \\\\
Trace comprehension & Correct explanation of a flagged/modified plan; review time; confidence calibration. & Tests whether provenance improves understanding rather than merely adding detail. \\\\
\bottomrule
\end{tabularx}
\end{table}

\subsection{Hypotheses and analysis
plan}\label{hypotheses-and-analysis-plan}

\begin{itemize}
\item
  H1 - Efficiency: AeroMaps reduces task completion time and
  navigational backtracking for map/planning tasks.
\item
  H2 - Error control: AeroMaps does not increase task error rate
  relative to the feature-equivalent baseline.
\item
  H3 - Workload: AeroMaps reduces NASA-TLX workload scores, particularly
  mental demand and frustration, without degrading task correctness.
\item
  H4 - Situation awareness: AeroMaps is non-inferior on pre-specified situation-awareness probes using a pre-registered margin of -10 percentage points in probe accuracy.
\item
  H5 - Inspectability: The decision trace improves correct explanation
  of risk-oriented planning outputs, even if review time increases.
\end{itemize}

For continuous outcomes, the primary analysis should use paired or
mixed-effects models with interface condition as a fixed effect and
participant as a random effect; order, prior EFB experience, and flight
experience can be included as pre-specified covariates. Binary/error
outcomes should use paired categorical or generalized mixed-effects
models. Report effect sizes and 95\% confidence intervals, not only
p-values. Because speed, workload, errors, and awareness can move in
different directions, conclusions should be based on the joint pattern
rather than a single favored metric.

\section{Discussion}\label{discussion}

\subsection{What the current work
establishes}\label{what-the-current-work-establishes}

The present work establishes a coherent system design, a working
interaction architecture described in implementation artifacts, a
structured distinction between live and simulated data paths, a
provenance mechanism for deterministic planning, and a reproducible
task-path audit. It also converts the informal product idea of ``make
aviation navigation feel more like the maps people already know'' into a
falsifiable hypothesis with explicit failure conditions. If pilots are
not faster, backtrack less, or experience lower workload - or if they
make more errors or lose awareness - then the design premise should be
revised.

\subsection{Why familiarity is a constraint, not a
shortcut}\label{why-familiarity-is-a-constraint-not-a-shortcut}

The research contribution is a selective-transfer rule rather than a claim of ``Google Maps for pilots'': reuse interaction patterns whose semantics survive the domain change, and preserve domain-specific representations wherever aviation imposes different state, authority, or consequence models. The negative-transfer literature is important here
\cite{ref9}. A familiar gesture can accelerate interaction while still
producing the wrong mental model if the consequences or state
transitions differ. The evaluation therefore treats errors and awareness
as co-primary safeguards against a superficial usability win.

\subsection{Observability and future
automation}\label{observability-and-future-automation}

The trace architecture currently records deterministic planning stages. Its research value is therefore inspectability, not a claim of model explainability: each planning stage can expose its context, output, latency, and status. If future versions add model-based advisory generation, the same provenance contract can extend to those calls without changing the pilot-facing review concept. Prior work has explored AI-enabled EFB concepts for future single-pilot operations \cite{ref16}; AeroMaps contributes an implementation pattern for keeping advisory provenance inspectable before such automation is treated as operationally meaningful.
\subsection{Engineering
implications}\label{engineering-implications}

The current centralized MapState architecture favors rapid iteration and
co-located state at the cost of modularity. Keeping MKMapView mounted was adopted to avoid repeated reconstruction observed during development. RQ5 requires an Instruments benchmark before that choice can be defended quantitatively: compare persistent-map and rebuild-on-tab-change configurations at 0, 100, and 500 traffic annotations, recording frame rate, peak/resident memory, tab-switch latency, and annotation-update latency. The persistent view also requires disciplined diffing of frequently updated state. Live traffic updates, map
clustering, SwiftUI observation, and external service calls create
different timing and reentrancy pressures. A production implementation
should progressively separate navigation, traffic, weather, planning,
and persistence domains, introduce authenticated data services, and add
explicit offline/failure behavior. These changes are engineering
prerequisites, not merely code-cleanliness improvements, because
predictable degradation is part of safe information access.

\subsection{Design implications beyond AeroMaps}\label{design-implications}

Three implications are intended to generalize beyond this prototype. First, familiarity should be transferred at the interaction-grammar level, not by copying domain semantics. Second, functions that require deeper detail can remain spatially anchored through progressive disclosure if critical state remains visible. Third, automated or rule-based recommendations should expose provenance as a first-class review artifact rather than as a hidden diagnostic log. These are design propositions to test, not universal claims.

\section{Limitations and Threats to
Validity}\label{limitations-and-threats-to-validity}

The current evidence is limited to the implemented interaction structure and software artifact. The interface, structural audit, and evaluation plan were produced by a single developer-researcher, which increases the risk of design and interpretation bias; independent replication and external review are needed. Weather values are simulated in the present build, traffic may use a procedural fallback, FFM planning is deterministic with development mocks/backends, and the external Explorer bridge remains an integration design. The centralized application architecture also requires stronger modularity, authentication, failure isolation, and privacy controls before deployment-oriented evaluation.

The future study also has threats to validity. A laboratory or simulator
task cannot reproduce every cockpit interruption, vibration, lighting
condition, turbulence exposure, thermal constraint, connectivity
failure, or operational consequence. Prior familiarity with commercial
EFBs may interact with the map-first design, and a feature-equivalent
baseline may still differ in subtle visual ways. Any future comparison with ForeFlight, Garmin Pilot, or FltPlan Go must record the exact application version, platform, subscription tier, date, and task configuration because commercial interfaces change over time. The protocol should
therefore record prior experience, counterbalance order, standardize
task content, pre-specify exclusion and analysis rules, and report both
learning and carryover effects.

\section{Reproducibility and Artifact Availability}\label{reproducibility-and-artifact-availability}

Supporting figure sources, structural task-path audit materials, evidence-boundary artifacts, and metadata are maintained with the project materials. The current application source repository is not public, so this version does not claim source-level reproducibility. A public tagged release should remove credentials, default to mock-data mode where appropriate, identify the exact commit, and include a short demonstration video before source-code reproducibility is claimed.

For a future empirical version, reproducibility should be strengthened
by archiving the exact Xcode project revision, build settings,
simulator/device configuration, mock data, trace schema, study task
scripts, baseline implementation, analysis code, and de-identified
outcome data where consent and privacy rules allow. A versioned artifact
should also record which services were live versus simulated during each
experiment.

\section{Conclusion}\label{conclusion}

AeroMaps contributes a selective-transfer rule for pilot-facing EFB design, an implemented SwiftUI/MapKit architecture with an inspectable planning trace, and a reproducible evidence boundary for separating implemented, simulated, and proposed behavior. Its 10-task structural audit shows that eight representative tasks are organized around the Map context, a design property rather than a human-performance result. The next decisive step is the pre-registered, feature-equivalent pilot study and runtime benchmark: only measured task time, errors, workload, situation awareness, trace comprehension, and Instruments data can determine whether the familiar interaction grammar produces a real advantage under aviation constraints.

\section*{Competing interests}
The author is the developer of AeroMaps.

\section*{Author responsibility}
The author reviewed the manuscript and accepts responsibility for its content, figures, analysis, interpretation, and claims.

\section*{Data and artifact availability}
Supporting figures and structural-audit materials are maintained by the author. The application source repository is not public in this version.

\appendix
\section{Planned task scripts and situation-awareness probes}\label{appendix-tasks}

The controlled study should use identical scenario data in both interface conditions. The following scripts define the intended task families; final wording, routes, and injected changes should be pre-registered before data collection.

\begin{enumerate}
\item Locate a specified airport and report runway/frequency information.
\item Construct a three-waypoint route from a supplied origin and destination.
\item Enter a specified aircraft loading scenario and determine whether W\&B remains within limits.
\item Open the weather briefing and report the requested ceiling/visibility/wind item from the study data.
\item Enable specified map layers and identify the requested overlay state.
\item Clear and rebuild a route after an injected destination change.
\item Recenter to current position and restore the required map mode.
\item Inspect nearby traffic and identify the designated callsign/altitude from the study feed.
\item Open the document/library context and locate a specified chart/document.
\item Review a flagged planning result and explain which planning stage produced the flag.
\end{enumerate}

Example situation-awareness probes should ask participants, without requiring them to navigate to a new information source, to state (i) the active route leg and next waypoint, (ii) the most relevant weather constraint presented in the scenario, (iii) whether a designated traffic contact is converging/diverging according to the displayed study state, and (iv) why a planning recommendation was flagged. Probe scoring and the -10 percentage-point non-inferiority margin must be pre-registered before recruitment.

\end{document}